\pdfoutput=1
\documentclass[journal]{IEEEtran}

\usepackage[T1]{fontenc}
\usepackage[utf8]{inputenc}
\usepackage{microtype}
\usepackage{cite}
\usepackage{amsmath,amssymb,amsfonts}
\usepackage{graphicx}
\usepackage{booktabs}
\usepackage{multirow}
\usepackage{array}
\usepackage{stfloats}
\usepackage[hyphens]{url}
\usepackage[hidelinks]{hyperref}

\graphicspath{{figures/}}
\renewcommand{\dbltopfraction}{0.52}
\renewcommand{\textfraction}{0.18}
\begin{document}
\bstctlcite{IEEEexample:BSTcontrol}

\title{Spectral Parameterization Reveals a Dissociation Between Chronological Age Prediction and Clinical Discrimination in EEG Brain-Age Modeling}

\author{Jasmeet~Singh~Bindra\textsuperscript{*} and Siddharth~Panwar%
\thanks{J.~S.~Bindra is with the Indian Knowledge System and Mental Health Applications (IKSMHA) Center, Indian Institute of Technology Mandi, Kamand, Himachal Pradesh 175075, India (corresponding author, e-mail: D24059@students.iitmandi.ac.in).}%
\thanks{S.~Panwar is with the School of Computing and Electrical Engineering, Indian Institute of Technology Mandi, Kamand, Himachal Pradesh 175075, India.}%
\thanks{This research received no specific grant from any funding agency in the public, commercial, or not-for-profit sectors. The authors declare no competing financial or non-financial interests. This study performed secondary analysis of de-identified, publicly available electroencephalography datasets under their respective access and data-use agreements; no new human data were collected.}%
}

\markboth{Preprint}%
{Bindra and Panwar: Spectral Parameterization in EEG Brain-Age Modeling}

\maketitle

\begin{abstract}
Electroencephalography (EEG) brain-age models fit chronological age regressions on reference cohorts and evaluate the residual brain-age gap (BAG) as a clinical marker. Whether lower chronological age error improves clinical discrimination remains unresolved, and patient cohorts frequently exhibit negative BAGs. We examined how separating aperiodic 1/f background activity (including spectral knee frequency) from periodic oscillatory peaks affects age prediction and case-control discrimination across 3,812 participants from the Temple University Hospital Abnormal EEG Corpus (TUAB; N=2,314), Two Decades Brainclinics Research Archive (TDBRAIN V3.1; N=1,299), and Leipzig Mind-Brain-Body dataset (LEMON; N=199). On TUAB, four converged raw-waveform deep networks achieved the lowest normal-test mean absolute error (MAE, 7.92 to 8.83 yr) alongside near-chance clinical discrimination (negative-BAG receiver operating characteristic area under the curve [AUC], 0.461 to 0.563). Conversely, parameterized spectral models preserved within-cohort discrimination (combined random forest AUC 0.727; aperiodic knee Ridge five-fold cross-validation AUC 0.747; knee frequency alone without explicit missingness indicators, 0.715), with comparable discrimination from direct age-residualized aperiodic parameters. Trajectory analysis and controlled 1/f whitening supported training-dependent attenuation of early-epoch aperiodic alignment in raw deep models. Locally fitted TDBRAIN models replicated transdiagnostic aperiodic discrimination (sex- and age-matched within 5 yr, AUC 0.712 to 0.780), whereas evaluated zero-shot TUAB-to-TDBRAIN spectral models showed near-chance clinical discrimination (0.473 to 0.535) despite LEMON healthy young-versus-older discrimination (0.907). Normal-only anomaly detection (0.798) achieved a higher AUC than scalar BAG. These findings support evaluating chronological age accuracy and clinical discrimination as distinct objectives in EEG normative modeling.
\end{abstract}


\section{Introduction}
\IEEEPARstart{N}{ormative} brain-age modeling quantifies individual deviations from reference aging trajectories by fitting a chronological age regressor on control recordings and evaluating the age-bias-corrected brain-age gap (BAG), defined as predicted minus chronological age \cite{cole2017tins,smith2019bias}. Complementing structural magnetic resonance imaging (MRI), resting-state electroencephalography (EEG) offers a scalable, temporally resolved functional modality sensitive to macroscopic cortical dynamics \cite{sun2019sleep,alzoubi2018,engemann2022neuroimage}.

Despite steady reductions in EEG age error using deep convolutional and temporal convolutional networks \cite{gemein2024imag,tveitstol2025tbme}, two empirical tensions complicate biomarker interpretation. First, achieving lower chronological age error does not reliably improve clinical discrimination: in structural MRI, Schulz \emph{et al.} \cite{schulz2025plosb} showed that constrained or lower-accuracy models achieve stronger disease separation, while in clinical EEG, Gemein \emph{et al.} \cite{gemein2026trci} reported that undecomposed spectral models often produce \emph{negative} clinical BAG (predicting patients as younger). Second, standard EEG brain-age pipelines use undecomposed bandpower, log-PSD bins, or raw waveforms. Because broadband aperiodic $1/f^{\chi}$ spectra broadly flatten from childhood into adulthood \cite{voytek2015aperiodic,hill2022dcn,leroy2025fnagi} across every canonical band \cite{donoghue2020specparam,merkin2023nba}, undecomposed features conflate narrowband oscillations with broadband background structure, including model-dependent spectral knee frequencies $f_k$ \cite{gao2020timescales,lu2026knees}.

While prior work established the MRI accuracy-discrimination trade-off \cite{schulz2025plosb} and negative clinical EEG-BAG from undecomposed power \cite{gemein2026trci}, how periodic versus aperiodic spectral representations contribute to this dissociation across tabular and raw-EEG deep models remains unresolved. We evaluate spectral parameterization, undecomposed baselines, and four raw-EEG deep architectures across 3,812 participants from routine clinical EEG (TUAB \cite{obeid2016tuh}, where normal interpretations indicate unremarkable clinical EEGs rather than verified clinical health), a multi-diagnosis psychiatric and neurological archive (TDBRAIN V3.1 \cite{vandijk2022tdbrain}), and a healthy adult cohort (LEMON \cite{babayan2019lemon}):
\begin{enumerate}
\item \textbf{Controlled dissociation:} On 60 s TUAB segments, we compare five tabular regressors, six spectral representations (including knee mode), and four deep architectures.
\item \textbf{Training-dependent aperiodic alignment:} Using training perturbations, epoch-level output alignment, and sham-controlled $1/f$ whitening, we characterize how early-epoch aperiodic alignment in raw deep models attenuates at convergence.
\item \textbf{Replication and transfer limits:} Across TDBRAIN and LEMON, we contrast matched ($\pm 5$ yr) local replication with near-chance zero-shot clinical transfer, age discrimination, and EC--EO stability.
\item \textbf{Alternative benchmarks:} Comparing scalar BAG against direct age-residualized spectra, anomaly detectors, and supervised classifiers clarifies complementary roles.
\end{enumerate}

\section{Related Work}
\subsection{EEG Brain-Age Modeling and Cross-Site Generalization}
Foundational EEG brain-age studies demonstrated that resting-state and sleep spectral features track chronological age across adulthood \cite{alzoubi2018,sun2019sleep,engemann2022neuroimage}. Deep temporal and convolutional networks trained on clinical archives such as TUAB subsequently lowered chronological age error below 8 yr while examining state versus trait variance in EEG-BAG \cite{gemein2024imag}. Multi-site benchmarks have further exposed substantial cross-dataset shifts for deep EEG age models \cite{tveitstol2025tbme} and highlighted peripheral artifact confounding in clinical EEG biomarkers \cite{bomatter2024ebiomed}. Recently, Gemein \emph{et al.} \cite{gemein2026trci} showed that undecomposed spectral power models systematically predict younger brain ages (negative BAG) across heterogeneous clinical and dementia cohorts, motivating direct investigation of the underlying spectral components.

\begin{table*}[t]
\centering
\caption{Comparison with Recent EEG Brain-Age and Spectral Decomposition Studies (2024--2026).}
\label{tab:related}
\scriptsize
\renewcommand{\arraystretch}{1.02}
\setlength{\tabcolsep}{2.8pt}
\begin{tabular}{@{}lccccccc@{}}
\toprule
\textbf{Study} & \textbf{Datasets (Subjects)} & \textbf{Spectral Decomp.} & \textbf{Knee ($f_k$)} & \textbf{Raw DL} & \textbf{Perturb./Control} & \textbf{Multi-Cohort} & \textbf{Alt. Normative} \\
\midrule
Hu \emph{et al.} (2024) \cite{xipi2024jbhi} & Multi-cohort EEG & Nonparam. ($\xi$-$\pi$) & No & No & No & No & No \\
Gemein \emph{et al.} (2024) \cite{gemein2024imag} & TUAB/TUEG ($\sim$2.3k) & None (raw/PSD) & No & TCN & No & No & No \\
Leroy \emph{et al.} (2025) \cite{leroy2025fnagi} & Clinical EEG (532) & Fixed $1/f$+per. & No & No & No & Norms only & No \\
Schulz \emph{et al.} (2025) \cite{schulz2025plosb} & Structural MRI & N/A (MRI) & No & No & Regularization & MRI cohorts & No \\
Tveitst{\o}l \emph{et al.} (2026) \cite{tveitstol2025tbme} & 5 EEG sites & None (raw) & No & CNN/TCN & No & Age transfer & No \\
Otero \emph{et al.} (2026) \cite{otero2026commbio} & Source EEG (1,228) & Alpha only & No & No & No & Dementia & No \\
Gemein \emph{et al.} (2026) \cite{gemein2026trci} & TUAB, CAU-EEG & None (bandpwr) & No & No & No & MCI/AD & No \\
\textbf{This study} & \textbf{3 cohorts (3,812)} & \textbf{\texttt{specparam} (Fix+Knee)} & \textbf{Yes} & \textbf{4 archs} & \textbf{72-run+$1/f$/Sham} & \textbf{TUAB/TDBRAIN/LEMON} & \textbf{Anom.+Direct+Sup.} \\
\bottomrule
\end{tabular}
\end{table*}

\subsection{Spectral Parameterization Across Aging and Clinical Cohorts}
Parameterizing neural power spectra into aperiodic $1/f$ components (offset, exponent, and optional knee) and narrowband periodic peaks prevents broadband power shifts from biasing oscillatory metrics \cite{donoghue2020specparam,xipi2024jbhi}. Whereas the nonparametric $\xi$-$\pi$ decomposition of Hu \emph{et al.} \cite{xipi2024jbhi} separates smooth aperiodic and periodic curves flexibly without imposing a parametric knee form, we employ parametric \texttt{specparam} modeling to obtain explicit fixed- and knee-mode parameters ($b, \chi, k, f_k$) that can be isolated and ablated directly. Across development and aging, aperiodic exponents generally decline \cite{voytek2015aperiodic,hill2022dcn,li2025lifespan,leroy2025fnagi}, whereas periodic alpha power and peak frequency follow non-monotonic growth-then-decline trajectories \cite{merkin2023nba,li2025lifespan,fnagi2025sgl}. Clinically, periodic slowing has been identified as an important spectral alteration in Alzheimer's disease and dementia \cite{kopcanova2024nbd,otero2026commbio}, whereas aperiodic exponents and characteristic spectral knee timescales ($f_k$) differ across broader psychiatric and neurological groups \cite{gao2020timescales,lu2026knees}. Because ocular and electromyographic (EMG) sources also modulate fitted aperiodic parameters \cite{trondle2026artifacts}, quantitative artifact-proxy controls are essential.

\subsection{Accuracy-Discrimination Trade-Offs and Alternative Normative Baselines}
In structural MRI, Schulz \emph{et al.} \cite{schulz2025plosb} established that stronger regularization or reduced chronological age accuracy can enhance case-control discrimination, and recent EEG representation benchmarks report divergent low-frequency aperiodic reliance across neural architectures and pretraining objectives \cite{kommineni2026aperiodic,bindra2026audit}. In parallel, one-class normative frameworks such as EVA-Net \cite{zhang2025evanet}, which learn continuous healthy prototypes without disease labels, and dense convolutional-transformer EEG encoders such as EEG-Deformer \cite{ding2025eegdeformer} motivate benchmarking scalar brain-age residuals against multivariate anomaly detection and direct spectral baselines. As positioned in Table~\ref{tab:related}, we systematically evaluate how explicit periodic versus aperiodic spectral representations influence chronological age prediction accuracy, within-cohort clinical discrimination, training-stage spectral dynamics, and cross-cohort transferability in normative resting-state EEG brain-age modeling.

\begin{figure*}[t]
\centering
\includegraphics[width=0.69\textwidth]{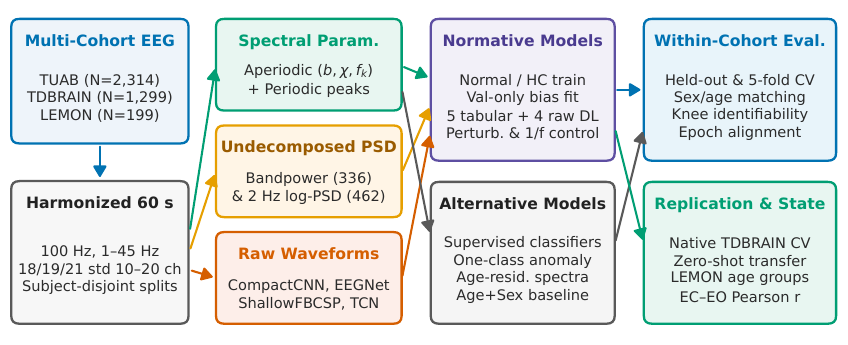}
\caption{Multi-cohort workflow across 3,812 participants (TUAB, TDBRAIN V3.1, LEMON). Harmonized 60 s segments (18, 19, or 21 standard 10--20 ch) feed spectral parameterization, undecomposed baselines, and four raw deep architectures, evaluated via normative modeling, alternative benchmarks, training perturbations with controlled $1/f$ whitening, and independent-cohort replication.}
\label{fig:framework}
\end{figure*}

\section{Materials and Methods}
\subsection{Datasets and Harmonized Preprocessing}
We analyzed three public resting-state EEG cohorts totaling 3,812 unique participants (Fig.~\ref{fig:framework}; Table~S1):
\begin{itemize}
\item \textbf{TUAB v3.0.1} \cite{obeid2016tuh}: 2,978 recordings from 2,314 subjects (1--89 yr; 15 sentinel ages excluded; 2,260 pure-label plus 54 mixed-label across sessions), split subject-disjointly into train (1,755: 1,049 normal, 752 abnormal), val (308: 183, 133), and test (251 pure-label: 147, 104); 5-fold CV pooled all 2,260 pure-label subjects.
\item \textbf{TDBRAIN V3.1} \cite{vandijk2022tdbrain}: 2,776 2-min recordings (1,390 \texttt{restEC}, 1,386 \texttt{restEO}; 1,299 subjects, 5.0--87.9 yr; 1,295 EC/EO pairs); \texttt{restEC} compared 868 patients (MDD 319, ADHD 196, SMC 89, OCD 47, PD 25, other 192) vs. 179 healthy controls (HC).
\item \textbf{LEMON (MPI-Leipzig EEG)} \cite{babayan2019lemon}: 400 EC/EO files (200 healthy adults; 1 lacking age excluded, leaving 398 files from 199 subjects: young $n=137$, mean 25.5 yr; older $n=62$, mean 67.7 yr; 198 paired EC/EO subjects; Section~S1).
\end{itemize}

Zero-phase FIR bandpass filtering (1--45 Hz) preceded MNE FFT resampling (\texttt{npad="auto"}) to 100 Hz (attenuating 50/60 Hz power without a separate notch), retaining each archive's distributed reference (TUAB \texttt{01\_tcp\_ar}, TDBRAIN archive-distributed reference, LEMON common-average/ICA), followed by $[-500, 500]\,\mu\text{V}$ clipping and 60 s segmentation (three TUAB/LEMON; two TDBRAIN; 21/19/18 canonical 10--20 ch; Section~S1). Missing channels ($\le 4$ in LEMON) were zero-filled in raw caches and \texttt{NaN} in tabular tables; fixed-mode 60 s vs. 120 s segments were also compared (Table~S3).

\subsection{Spectral Parameterization and Baselines}
Welch PSDs (4 s Hann windows, 50\% overlap, 0.25 Hz) were parameterized per channel and 60 s segment over 1--45 Hz via \texttt{specparam} v2.0.0rc6 \cite{donoghue2020specparam} and averaged per recording. In \emph{fixed} mode,
\begin{equation}
\log_{10} P(f) = b - \chi \log_{10}(f) + \sum_{m=1}^{M} A_m \exp\!\left(-\frac{(f - c_m)^2}{2 w_m^2}\right),
\end{equation}
with offset $b$, exponent $\chi$, and peaks ($c_m, A_m, w_m$; \texttt{peak\_width\_limits}=(1, 8) Hz, $\le 6$ peaks, min height 0.05; Section~S1). In \emph{knee} mode, the aperiodic term is $b - \log_{10}(k + f^{\chi})$, giving $f_k = k^{1/\chi}$ when $k > 0, \chi > 0.1$ (else \texttt{NaN}) \cite{gao2020timescales}. Six representations were built (21-ch TUAB input dims): \texttt{ap\_fixed} (42: $b, \chi$), \texttt{ap\_knee} (84: $b, k, f_k, \chi$; $[0.5\%, 99.5\%]$ Winsorization after $f_k$), \texttt{per} (315: highest peak per band $\delta$--$\gamma$), \texttt{ap\_per} (357), undecomposed \texttt{bandpower} (336: 16/ch total/log/rel powers, $\theta/\beta, \delta/\alpha$, entropy, SEF50/90), and 2 Hz \texttt{psd\_bins} (462).

\subsection{Normative Models, Deep Architectures, and Alternative Benchmarks}
Each representation was paired with five tabular regressors trained solely on normal/HC recordings (Section~S2): Ridge ($\alpha \in [10^{-2}, 10^4]$), ElasticNet, RF (300 trees, \texttt{min\_samples\_leaf}=4) \cite{breiman2001rf}, XGBoost \cite{chen2016xgboost}, and MLP (128--64). The default pipeline used \texttt{SimpleImputer(strategy="median", add\_indicator=True)} (expanded counts and \texttt{add\_indicator=False} checks in Section~S2, Table~S3). Four raw-EEG deep models trained on identical 60 s segments ($21 \times 6000$ tensors standardized by training channel-wise global mean/SD, preserving recording amplitude variance; 3 seeds + ensembles; \texttt{SmoothL1Loss} $\beta=0.5$ on z-scored age, AdamW $\text{lr}=10^{-3}$, wd $10^{-3}$, batch 64, up to 60 epochs patience 10, best val normal-MAE checkpoint; Section~S4): EEGNet (7.3k) \cite{lawhern2018eegnet}, ShallowFBCSPNet (55.3k) \cite{schirrmeister2017shallow}, Compact1D-CNN (198.1k), and ResNet1D-TCN (280.7k) \cite{bai2018tcn,gemein2024imag}. Segment predictions averaged per recording and subject; TUEG-pretrained foundation models (e.g., LaBraM \cite{jiang2024labram}) were excluded on TUAB.

Age-bias correction was fit strictly on independent normal/HC validation recordings via linear error-on-age regression \cite{smith2019bias} (85/15 inner subject split in 5-fold CV; nonlinear sensitivity checks; reported MAEs are pre-correction). No clinical labels informed normative training or checkpointing; leading estimators were selected descriptively from the complete $6\times 5$ comparison grid (Table~S2; exploratory on test, corroborated by 5-fold CV). We define \emph{clinical discrimination} as subject-level $\text{AUC}(-\text{BAG})$, where values above 0.50 indicate discrimination in the expected direction \cite{gemein2026trci}. Alternative TUAB benchmarks comprised age+sex LogReg, direct age-residualized spectral baselines ($r_i = m_i - (\hat{\alpha}_0 + \hat{\alpha}_1 \text{age}_i)$ fit on training normals with pre-specified sign: $+r_i$ for $\bar{\chi}$, $-r_i$ for in-range $\log_{10} f_k$; Section~S3), normal-only anomaly detectors (Isolation Forest \cite{liu2008iforest}, OCSVM, Mahalanobis), and supervised classifiers.

\subsection{Perturbations, Spectral Whitening, and Statistical Analysis}
Seventy-two Compact1D-CNN and ResNet1D-TCN runs (3 seeds $\times$ 12 regimes) swept fixed early stopping (epochs 2, 4, 8), subsampling (6\%--50\%), weight decay ($0.1, 0.5$), and width ($0.25\times, 0.5\times$) \cite{schulz2025plosb}. Separate trajectory runs (same optimizer, up to 60 epochs) tracked output correlations with tabular BAGs and partial $r$ with $\bar{\chi}$. Per-channel amplitude-space $1/f$ whitening preceded channel standardization:
\begin{equation}
X_{\text{white}}(f) = X(f) \big/ \sqrt{\hat{P}_{\text{trend}}(f) / \bar{P}}, \quad f \in [1, 45]\text{ Hz},
\end{equation}
where $\log_{10}\hat{P}_{\text{trend}}(f)$ is the log-linear fit and $\bar{P}$ preserves mean log-power, retaining phase and largely preserving peak prominence (Section~S4). Retraining from scratch on whitened inputs assesses information availability under modified spectra rather than attributing an intact model's internal representations, benchmarked against a magnitude-matched zero-slope log-frequency sham (shared-phase sinusoid orthogonalized to constant/linear $\log_{10} f$ trends, matched per channel to whitening centered $\log_{10}$-PSD RMS: per-ch 0.502 vs. 0.495; ch-avg 0.502 vs. 0.492).

On TDBRAIN, we separated zero-shot TUAB transfer from locally fitted symmetric subject-level 5-fold CV (native DL: batch 32, up to 50 epochs): each fold split 80\% HC into 80/20 training and independent bias-calibration subsets and assigned clinical participants across five diagnosis- and age-stratified disjoint folds so both groups received single-model predictions. Selected pairwise ROC comparisons used DeLong tests \cite{delong1988} with Holm-Bonferroni correction (fold mean $\pm$ SD AUCs, conditional OOF DeLong, 95\% bootstrap CIs). Demographic matching used 1:1 greedy sex and $\pm 5$ yr age matching without replacement (pair-resampled CIs, Wilcoxon tests). Multivariable logistic models adjusted BAG for age, sex, clipping, EMG gamma (30--45 Hz), EOG delta (1--4 Hz), and 40--45/20--30 Hz ratio \cite{trondle2026artifacts}.

\begin{table*}[t]
\centering
\caption{Main TUAB Benchmark (Harmonized 60 s): Official Test ($n=251$ Pure-Label Subjects; 83 Sex- and Age-Matched Pairs Within $\pm 5$ yr) and 5-Fold Subject CV ($N=2,260$). Raw DL Reports 3-Seed Mean $\pm$ SD (Test) and 3-Seed Ensemble Matched AUC.}
\label{tab:tuab_main}
\scriptsize
\renewcommand{\arraystretch}{1.00}
\setlength{\tabcolsep}{1.8pt}
\begin{tabular}{@{}llcccccc@{}}
\toprule
\textbf{Paradigm / Repr.} & \textbf{Model (Feat./Par.)} & \textbf{MAE (yr)} & \textbf{$R^2$} & \textbf{Test AUC [95\% CI]} & \textbf{$d$} & \textbf{Matched (83 pr)} & \textbf{5-Fold OOF [95\% CI]} \\
\midrule
\multicolumn{8}{@{}l}{\emph{Normative Scalar BAG: Spectral Parameterization}} \\
Combined (\texttt{ap\_per}) & RF (357) & 11.51 & 0.277 & \textbf{0.727} [0.659, 0.794] & $-0.856$ & \textbf{0.696} ($p=3.9\times 10^{-5}$) & 0.698 [0.677, 0.721] \\
Aperiodic knee (\texttt{ap\_knee}) & Ridge (84) & 12.88 & 0.082 & 0.705 [0.638, 0.771] & $-0.669$ & 0.687 ($p=1.1\times 10^{-4}$) & \textbf{0.747} [0.725, 0.768] \\
Knee no-offset (offset-free) & Ridge (63) & 13.23 & --- & \textbf{0.737} [0.671, 0.799] & --- & --- & 0.744 [0.723, 0.765]\textsuperscript{\ddag} \\
Knee freq. only ($f_k$) & Ridge (21) & --- & --- & --- & --- & --- & 0.689 [0.667, 0.713] \\
Aperiodic fixed (\texttt{ap\_fixed}) & RF (42) & 13.29 & 0.082 & 0.636 [0.565, 0.704] & $-0.429$ & 0.584 ($p=0.146$) & 0.622 [0.599, 0.646] \\
Periodic peaks (\texttt{per}) & RF (315) & 11.60 & 0.275 & 0.642 [0.572, 0.711] & $-0.539$ & 0.604 ($p=0.021$) & 0.597 [0.573, 0.620] \\
\midrule
\multicolumn{8}{@{}l}{\emph{Normative Scalar BAG: Undecomposed Spectral Baselines}} \\
Canonical bandpower & RF (336) & 12.99 & 0.147 & 0.642 [0.573, 0.715] & $-0.432$ & 0.601 ($p=0.036$) & 0.617 [0.593, 0.640] \\
2 Hz log-PSD bins & RF / Ridge (462) & 12.67 & 0.181 & 0.667 [0.597, 0.738] & $-0.549$ & 0.622 ($p=0.023$) & 0.663 [0.641, 0.686]\textsuperscript{\dag} \\
\midrule
\multicolumn{8}{@{}l}{\emph{Normative Scalar BAG: Raw-Waveform Deep Learning (3-Seed Mean $\pm$ SD)}} \\
Raw EEG waveform & ShallowFBCSP (55.3k) & \textbf{7.92 $\pm$ 0.17} & \textbf{0.604} & 0.525 $\pm$ 0.032 (ens 0.526) & $-0.064$ & 0.548 ($p=0.422$) & --- \\
Raw EEG waveform & ResNet1D-TCN (280.7k) & 8.24 $\pm$ 0.42 & 0.554 & 0.464 $\pm$ 0.040 (ens 0.461) & $+0.166$ & 0.481 ($p=0.602$) & --- \\
Raw EEG waveform & EEGNet (7.3k) & 8.82 $\pm$ 0.25 & 0.533 & 0.557 $\pm$ 0.045 (ens 0.563) & $-0.218$ & 0.571 ($p=0.112$) & --- \\
Raw EEG waveform & Compact1D-CNN (198.1k) & 8.83 $\pm$ 0.37 & 0.494 & 0.496 $\pm$ 0.041 (ens 0.492) & $+0.049$ & 0.501 ($p=0.706$) & --- \\
\midrule
\multicolumn{8}{@{}l}{\emph{Alternative Benchmarks on Official Test ($n=251$)}} \\
Demogr. / Direct spectra & Age+Sex / $\bar{\chi}$ / $\log f_k$ & --- & --- & 0.697 / 0.722 / 0.691 & --- & 0.506 / 0.702 / 0.687 & --- \\
Normal-only anomaly & IsoForest / OCSVM (\texttt{ap\_per}) & --- & --- & 0.798 / 0.783 & --- & --- & --- \\
Direct supervised & RF (\texttt{ap\_per} / \texttt{bandp.}) & --- & --- & 0.883 / 0.883 & --- & --- & --- \\
\bottomrule
\multicolumn{8}{@{}l}{\footnotesize \textsuperscript{\dag}Best 5-fold: Ridge (MAE 9.83; RF 0.654). \textsuperscript{\ddag}Common 5-fold split (folds $0.745 \pm 0.022$). Counts show spectral inputs before imputation indicators.}
\end{tabular}
\end{table*}

\section{Results}
\subsection{Accuracy-Discrimination Dissociation and Knee Reliability on TUAB}
\begin{figure*}[t]
\centering
\includegraphics[width=0.74\textwidth]{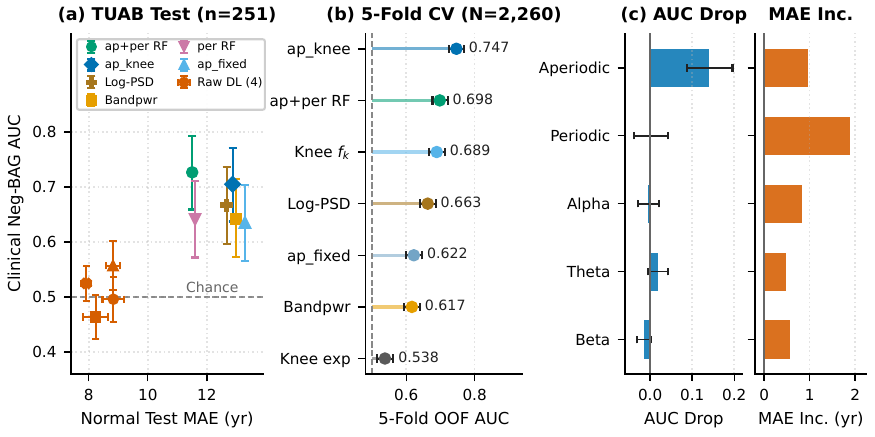}
\caption{TUAB dissociation and spectral attribution. (a) Official test ($n=251$) normal MAE vs. Neg-BAG AUC (tabular: 95\% bootstrap CI; raw DL: 3-seed mean $\pm$ SD). (b) Five-fold CV ($N=2,260$) point estimates and 95\% CIs highlighting $f_k$. (c) Feature-group permutation of \texttt{ap\_per} RF (95\% CI on AUC drop) separating periodic MAE sensitivity ($+1.89$ yr, AUC drop 0.001) from aperiodic clinical attribution (0.139 [0.088, 0.196]).}
\label{fig:tuab_dissoc}
\end{figure*}

Across TUAB (Table~\ref{tab:tuab_main}; complete comparison in Supplementary Table~S2), chronological age accuracy and clinical discrimination were strongly dissociated (Fig.~\ref{fig:tuab_dissoc}a). All four raw deep architectures achieved lower normal-test MAE (7.92--8.83 yr) than selected headline tabular models (11.51--13.29 yr; full grid down to 9.51 yr) yet yielded near-chance clinical discrimination (ensemble AUC 0.461--0.563; matched 0.481--0.571, all Wilcoxon $p > 0.11$).

On official test, \texttt{ap\_per} RF (0.727, $d=-0.856$) surpassed all four raw deep ensembles (DeLong $\Delta=+0.164$ to $+0.266$, $p_{\text{Holm}} \le 1.1\times 10^{-4}$; Table~S4) and \texttt{ap\_fixed}, \texttt{per}, \texttt{bandpower}, and \texttt{psd\_bins} RF ($p_{\text{Holm}} \le 0.038$). Because abnormal test subjects were older (56.7 vs. 44.6 yr), unmatched age+sex scored 0.697 (matched 0.506 [0.495, 0.517]); after sex and $\pm 5$ yr age matching (83 pairs, $|\Delta\text{age}|=1.16$ yr), \texttt{ap\_per} RF (0.696) and \texttt{ap\_knee} Ridge (0.687) kept discrimination while deep models stayed near chance.

On 5-fold CV ($N=2,260$, age- and label-stratified with 85/15 inner-val bias calibration; Fig.~\ref{fig:tuab_dissoc}b), \texttt{ap\_knee} Ridge led scalar BAG (0.747, folds $0.748 \pm 0.028$, $d=-0.861$), surpassing \texttt{ap\_per} RF (0.698, folds $0.698 \pm 0.023$), \texttt{psd\_bins} Ridge (0.663), \texttt{ap\_fixed} RF (0.622), and \texttt{bandpower} RF (0.617; Table~S4). Knee frequencies $f_k$ alone (with added missingness indicators) reached 0.689 ($d=-0.683$), vs. 0.536 for offset and 0.538 for exponent.

Across 62,538 recording-level channel estimates (Table~S3), 81.1\% were finite (85.5\% normal vs. 76.4\% abnormal) and 75.6\% of all (93.3\% of finite) lay in 1--45 Hz (median 7.13 Hz; normal 9.66 vs. abnormal 4.74 Hz; knee $R^2$ 0.931 vs. 0.920). Masking invalid $k, f_k$ (out-of-range or $R^2 < 0.85$) with median imputation yielded \texttt{ap\_knee} Ridge 0.713, while binary missingness indicators alone scored 0.423 [0.398, 0.447] (0.577 reversed), showing weaker discrimination from missingness alone though class-dependent fitting failures may contribute. Without missingness indicators (\texttt{add\_indicator=False}; Table~S3), full \texttt{ap\_knee} Ridge fell to 0.692 (offset-free 0.702), whereas pure 21-feature \texttt{knee\_fk} rose to 0.715 (test 0.712; masked 1--45 Hz $R^2 \ge 0.85$: 0.716), \texttt{ap\_per} RF stayed 0.696 (test 0.712), and strict inclusion ($\ge 50\%$ valid knees, $n=1,753$: 1,096 normal, 657 abnormal) reached 0.755. Offset-free models kept discrimination (\texttt{ap\_knee\_no\_offset} test 0.737, 5-fold 0.744 with indicators); on 120 s fixed-mode segments, \texttt{ap\_per} RF led (0.705 vs. \texttt{ap\_fixed} 0.622, \texttt{per} 0.581).

\subsection{Permutation, Sensitivity Checks, and Alternative Baselines}
Feature-group permutation of \texttt{ap\_per} RF (Fig.~\ref{fig:tuab_dissoc}c; Table~S5) showed distinct test-time effects: permuting all 315 periodic features raised age MAE by $+1.89$ yr with negligible AUC drop (0.001 [$-0.038, 0.043$]), whereas permuting the 42 aperiodic features reduced $\Delta\mu$ ($-4.34$ to $-1.75$ yr) and lowered AUC by 0.139 [0.088, 0.196]. Post-hoc averaging of standalone \texttt{ap\_fixed} and \texttt{per} BAGs reached 0.669, consistent with periodic calibration during joint fitting.

Four of five \texttt{ap\_per} estimators achieved statistically significant gains over raw CNN (RF 0.727, Ridge 0.652, XGBoost 0.651, MLP 0.647, $p_{\text{Holm}} \le 0.008$; ElasticNet 0.549; Table~S2). RF beat XGBoost (5-fold 0.698 vs. 0.638) with lower normal residual SD (4.65 vs. 6.99 yr) at similar $\Delta\mu$ ($-4.34$ vs. $-4.56$ yr). Linear, quadratic, spline, and LOWESS bias corrections preserved ordering (\texttt{ap\_per} RF 0.720--0.738; \texttt{ap\_knee} 0.678--0.715; raw CNN 0.473--0.513; Fig.~S1a, Table~S6). Adjusted for age, sex, clipping, EMG gamma, EOG delta, and 40--45 / 20--30 Hz ratio (Table~S7), \texttt{ap\_per} RF ($\text{OR}=2.03$, $p=1.3\times 10^{-4}$) and \texttt{ap\_knee} Ridge ($\text{OR}=1.56$, $p=0.015$) remained significant, persisting across low-EMG (0.710), low-EOG (0.650), and zero-clipping (0.725) subgroups.

Among alternative benchmarks (Table~\ref{tab:tuab_main}, Fig.~S1b, Table~S8), direct age-residualized $\bar{\chi}$ (0.722 [0.651, 0.792]; matched 0.702) and $\log_{10} f_k$ (0.691 [0.626, 0.755]; matched 0.687) achieved AUCs comparable to scalar BAG. Normal-only Isolation Forest on \texttt{ap\_per} (0.798; OCSVM 0.783) achieved a higher AUC than undecomposed anomaly baselines (0.722--0.773) and scalar BAG, whereas supervised RF achieved the same observed AUC (0.883) on \texttt{ap\_per} and \texttt{bandpower}.

\subsection{Training Perturbations, Epoch Alignment, and \texorpdfstring{$1/f$}{1/f} Whitening}
\begin{figure*}[t]
\centering
\includegraphics[width=0.74\textwidth]{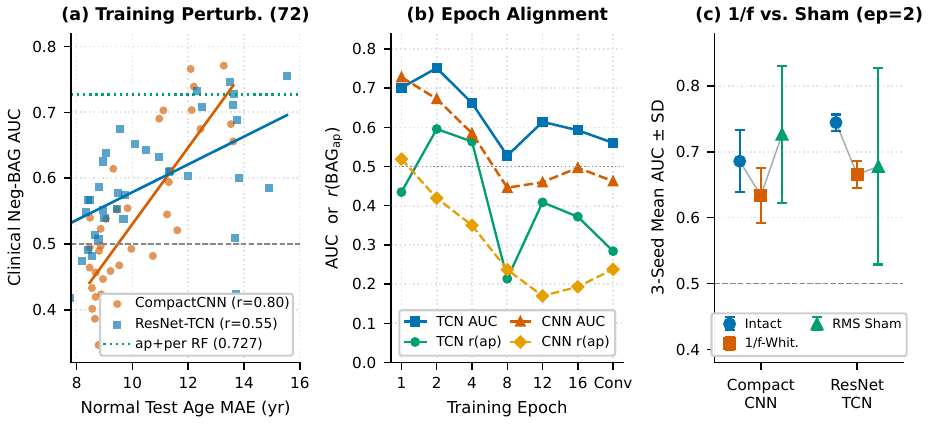}
\caption{Spectral correlates of training-dependent clinical attenuation on TUAB. (a) 72-run perturbation analysis showing positive MAE--AUC correlation for Compact1D-CNN ($r=0.80$/0.90) and ResNet1D-TCN ($r=0.55$/0.74). (b) Epoch output alignment (3-seed means): AUC and \texttt{ap\_fixed} BAG $r$ are highest early in training. (c) Paired epoch-2 control (3-seed mean $\pm$ SD; ensemble CIs in text/Table~S10): $1/f$ whitening reduces AUC vs. intact inputs in both architectures and vs. matched sham in Compact1D-CNN (TCN sham vs. whitened CI includes zero).}
\label{fig:perturb}
\end{figure*}

Across 72 perturbation runs (Fig.~\ref{fig:perturb}a; Table~S9), normal MAE correlated positively with clinical AUC across runs and 12 regime means: Compact1D-CNN run $r=0.80$, regime $r=0.90$ ($p=6.2\times 10^{-5}$); ResNet1D-TCN run $r=0.55$, regime $r=0.74$ ($p=0.0061$, $\rho=0.82$). Weight decay and width scaling converged to low MAE (8.59--9.20 yr) and near-chance AUC (0.422--0.594), whereas epoch-2 stopping and 6\% subsampling elevated AUC to 0.649--0.736.

In trajectory runs (Fig.~\ref{fig:perturb}b; Table~S10), clinical AUC and aperiodic output alignment were highest early in training: Compact1D-CNN epoch 1 (MAE 12.45 yr, AUC 0.728, $r(\text{BAG}_{\text{ap}})=+0.519$, partial $r(\bar{\chi}\mid\text{age})=-0.347$) and ResNet1D-TCN epoch 2 (MAE 13.22 yr, AUC 0.751, $r(\text{BAG}_{\text{ap}})=+0.596$, $r(\text{BAG}_{\text{knee}})=+0.479$, partial $r=-0.345$). At convergence (MAE 8.31--8.52 yr), aperiodic alignment fell ($r=0.238$ CNN, $0.284$ TCN) with near-chance AUC (0.463--0.560); periodic $r$ rose in TCN (0.230 to 0.413) but fell in CNN (0.514 to 0.351).

Amplitude-space $1/f$ whitening flattened 1--45 Hz slope (1.45 to 0.12) while retaining alpha/beta peak prominence ($r=0.998$, 120 test segments), whereas the magnitude-matched sham preserved slope (1.51; Fig.~S1c). Converged Compact1D-CNN showed similar MAE (8.68 vs. 8.83 yr, AUC 0.496). In paired epoch-2 ensembles (Fig.~\ref{fig:perturb}c, Table~S10), $1/f$ whitening reduced AUC vs. intact inputs in both Compact1D-CNN (0.694 vs. 0.642; $\Delta=+0.052$ [$+0.010, +0.095$], nominal $p=0.016$) and ResNet1D-TCN (0.765 vs. 0.689; $\Delta=+0.075$ [$+0.023, +0.125$], nominal $p=0.0037$). Against the magnitude-matched sham, CNN sham elevated AUC above intact (0.773; intact$-$sham $-0.079$ [$-0.145, -0.012$], nominal $p=0.017$; sham$-$whitened $+0.131$ [$+0.057, +0.203$], nominal $p=0.0003$), whereas TCN sham matched intact (0.756; intact$-$sham $+0.009$) with an inconclusive sham$-$whitened CI ($+0.066$ [$-0.010, +0.135$], nominal $p=0.073$).

\subsection{Independent-Cohort Replication (TDBRAIN) and Transfer Limits (LEMON)}
On locally fitted native TDBRAIN (\texttt{restEC}, symmetric subject-level 5-fold CV, 179 HC vs. 868 clinical; Table~\ref{tab:external}), \texttt{ap\_fixed} Ridge (HC MAE 11.65 yr) led clinical discrimination (0.751 [0.711, 0.791], folds $0.754 \pm 0.052$, $d=-0.894$), surpassing \texttt{ap\_per} (0.633), \texttt{per} (0.598), \texttt{bandpower} (0.652), \texttt{psd\_bins} (0.643), and native deep models (0.489--0.582; all $p_{\text{Holm}} \le 8.1\times 10^{-6}$).

\begin{table*}[b]
\centering
\caption{Independent-Cohort Replication on Native TDBRAIN V3.1 (Symmetric 5-Fold CV, \texttt{restEC}) and Zero-Shot Transfer from TUAB (TDBRAIN Healthy Age, TDBRAIN Clinical Transfer, and LEMON Young-vs-Older Age-Group Discrimination).}
\label{tab:external}
\scriptsize
\renewcommand{\arraystretch}{1.00}
\setlength{\tabcolsep}{1.8pt}
\begin{tabular}{@{}lcccccccc@{}}
\toprule
\textbf{Model} & \multicolumn{5}{c}{\textbf{Native TDBRAIN (\texttt{restEC}) AUC (Symmetric / Matched $\pm 5$ yr)}} & \multicolumn{3}{c}{\textbf{Zero-Shot from TUAB ($\to$)}} \\
\cmidrule(lr){2-6}\cmidrule(lr){7-9}
 & \textbf{MAE (yr)} & \textbf{All (868/179)} & \textbf{MDD (319/161)} & \textbf{ADHD (196/105)} & \textbf{SMC (89/48)} & \textbf{TD HC $r$} & \textbf{TD Clin.} & \textbf{LEMON Y/O} \\
\midrule
\texttt{ap\_fixed} Ridge/RF\textsuperscript{\dag} & 11.65 & \textbf{0.751}/\textbf{0.712} & \textbf{0.767}/\textbf{0.745} & \textbf{0.749}/\textbf{0.719} & \textbf{0.750}/\textbf{0.766} & 0.452 & 0.501 & 0.713 \\
\texttt{ap\_knee} Ridge & 11.52 & 0.621/0.596 & 0.606/0.609 & 0.619/0.616 & 0.691/0.701 & --- & --- & --- \\
\texttt{per} Ridge/RF\textsuperscript{\dag} & 10.87 & 0.598/0.593 & 0.625/0.617 & 0.501/0.575 & 0.701/0.642 & 0.564 & 0.535 & 0.831 \\
\texttt{ap\_per} Ridge/RF\textsuperscript{\dag} & \textbf{9.45} & 0.633/0.589 & 0.622/0.593 & 0.613/0.604 & 0.700/0.643 & \textbf{0.695} & 0.494 & \textbf{0.907} \\
\texttt{bandpower} Ridge/RF\textsuperscript{\dag} & 10.72 & 0.652/0.629 & 0.616/0.646 & 0.715/0.654 & 0.559/0.633 & 0.569 & 0.506 & 0.818 \\
\texttt{psd\_bins} Ridge/RF\textsuperscript{\dag} & 9.71 & 0.643/0.597 & 0.586/0.599 & 0.745/0.635 & 0.529/0.586 & 0.576 & 0.473 & 0.791 \\
Raw Compact1D-CNN & 10.85 & 0.582/0.590 & 0.589/0.594 & 0.560/0.567 & 0.595/0.667 & 0.680 & --- & --- \\
Raw ResNet1D-TCN & 13.30 & 0.489/0.481 & 0.505/0.498 & 0.468/0.508 & 0.531/0.600 & 0.715 & --- & --- \\
\bottomrule
\multicolumn{9}{@{}l}{\footnotesize \textsuperscript{\dag}Native: Ridge ($n=179$ HC); zero-shot: TUAB RF (19/18 ch). Matched OCD (47 pr): 0.780; PD (24 pr): 0.734; LEMON CIs in Table~S11.}
\end{tabular}
\end{table*}

\begin{figure*}[t]
\centering
\includegraphics[width=0.72\textwidth]{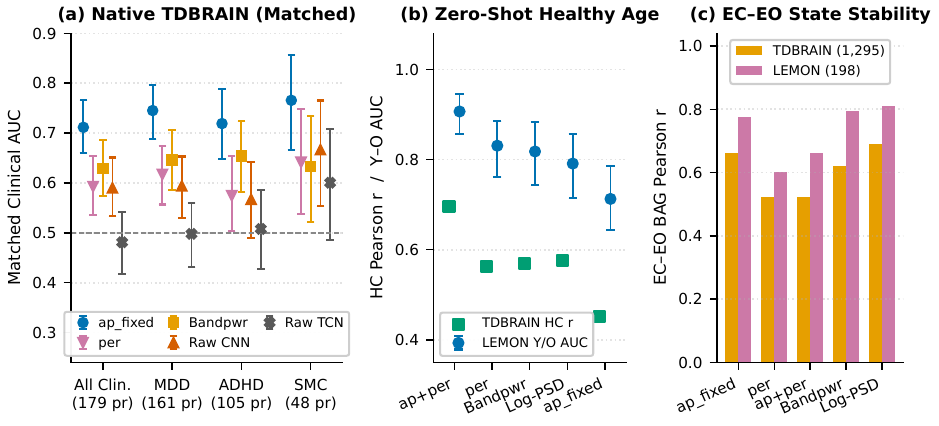}
\caption{Independent-cohort replication and transfer across TDBRAIN V3.1 and LEMON. (a) Matched ($\pm 5$ yr) clinical AUC on native TDBRAIN (\texttt{restEC}; pair-resampled 95\% CI). (b) Zero-shot healthy age from TUAB RF models (separate categorical series): TDBRAIN HC Pearson $r$ (squares) and LEMON Y/O AUC with 95\% CI (circles). (c) Paired EC--EO BAG Pearson $r$ across 1,295 TDBRAIN and 198 LEMON participants.}
\label{fig:external}
\end{figure*}

Under sex and $\pm 5$ yr age matching (Fig.~\ref{fig:external}a), \texttt{ap\_fixed} Ridge separated all clinical cases (0.712, $p=2.7\times 10^{-10}$), MDD (0.745), ADHD (0.719), SMC (0.766), and OCD (47 pr, 0.780, $p=1.1\times 10^{-6}$), vs. 0.481--0.590 for native deep models on pooled clinical cases (0.600--0.667 SMC), matching steeper patient exponents (MDD 1.11, SMC 1.09, ADHD 1.37 vs. HC 0.99). Periodic \texttt{per} Ridge separated Parkinson's (0.743) and SMC (0.701) but not ADHD (0.501); eyes opening (\texttt{restEO}; Table~S11) lowered native \texttt{ap\_fixed} AUC to 0.637.

In zero-shot transfer (Fig.~\ref{fig:external}b; Table~\ref{tab:external}), among spectral tabular models \texttt{ap\_per} RF led healthy age transfer on TDBRAIN HC ($r=0.695$, MAE 12.62 yr; ResNet1D-TCN achieved $r=0.715$) and LEMON Y/O discrimination (EC 0.907 vs. \texttt{bandpower} 0.818; EO 0.881 vs. 0.736), while evaluated zero-shot TUAB-to-TDBRAIN \emph{clinical} spectral models showed near-chance AUC (0.473--0.535; Table~S11). Across paired EC/EO recordings (Fig.~\ref{fig:external}c), \texttt{ap\_fixed} kept higher EC--EO Pearson $r$ than \texttt{per} (TDBRAIN 0.661 vs. 0.523; LEMON 0.774 vs. 0.602), and positive EO BAG shifts ($+2.21 \pm 4.30$ yr TDBRAIN; $+1.45 \pm 4.55$ yr LEMON).

\section{Discussion}
\subsection{Aperiodic Contributions to Negative EEG-BAG}
A persistent puzzle in clinical EEG brain-age research is why reference-trained models frequently yield negative BAG (younger predicted ages) in patients \cite{gemein2026trci}, opposite to accelerated-aging signals in structural MRI \cite{cole2017tins}. Across healthy development and adulthood, resting-state EEG power spectra generally flatten as the aperiodic exponent $\chi$ decreases \cite{voytek2015aperiodic,hill2022dcn,leroy2025fnagi}. Conversely, abnormal routine clinical EEGs on TUAB and multiple psychiatric outpatient groups on TDBRAIN exhibit steeper fitted exponents and shifted spectral knees. Projecting steeper clinical spectra onto a flattening normative aging axis maps patient recordings toward younger chronological ages, generating negative BAG.

Distinguishing levels of inference is essential. Differences in fitted spectral parameters and case-control discrimination were observed in our analyses, and the alignment between direct age-residualized aperiodic parameters ($\bar{\chi}, \log_{10} f_k$) and scalar BAG supports aperiodic spectral structure as an important contributor to normative residuals. By contrast, interpreting steeper exponents as synaptic E/I shifts \cite{gao2017ei,brake2024natcomm} or linking $f_k$ to cellular synaptic decay timescales \cite{gao2020timescales,lu2026knees} remains a literature-motivated biophysical hypothesis rather than a quantity directly measured by scalp EEG.

Our TDBRAIN subtype profile also helps contextualize divergent findings across prior spectral studies. Whereas Alzheimer's disease studies highlight periodic alpha slowing \cite{kopcanova2024nbd,otero2026commbio}, transdiagnostic psychiatric cohorts emphasize broadband aperiodic exponents and knee structure \cite{lu2026knees}. On TDBRAIN, periodic-only BAG separated Parkinson's disease and older adults with subjective memory complaints (a clinical complaint rather than confirmed neurodegenerative disease) yet performed near chance in ADHD, whereas fixed-mode aperiodic BAG showed discrimination across MDD, ADHD, SMC, and OCD. TUAB abnormal EEG detection reflects broad electroencephalographer impressions rather than psychiatric diagnoses; why knee-mode features led on large-sample TUAB while simpler fixed-mode Ridge led on smaller-sample TDBRAIN ($n=179$ HC) is consistent with bias-variance trade-offs when estimating extra nonlinear parameters, though sample-size-matched testing is needed to confirm this. Eyes opening also attenuated TDBRAIN fixed-mode discrimination and shifted BAG positively, highlighting the state dependence of resting-state EEG phenotypes \cite{cond2026nba}.

\subsection{Training-Dependent Attenuation of Aperiodic Alignment}
Our perturbation experiments extend the MRI accuracy-discrimination paradox \cite{schulz2025plosb} to EEG and characterize its spectral correlates. Across four deep architectures, training for chronological age prediction yielded near-chance clinical discrimination, showing that attenuation is not attributable solely to architectural differences. Clinical discrimination and aperiodic output correlation were highest during early training epochs (1--2), after which continued training lowered chronological error alongside reduced aperiodic output alignment. Because output correlations do not directly measure internal layer attributions, and because periodic output alignment rose in ResNet1D-TCN yet declined in Compact1D-CNN, the transition is both architecture- and training-dependent rather than a universal aperiodic-to-periodic handoff.

Aperiodic whitening reduced early-epoch discrimination relative to intact inputs in both architectures, with stronger evidence for specificity relative to the magnitude-matched sham in Compact1D-CNN (though the sham elevated CNN AUC above intact inputs, showed higher seed variability, and yielded an inconclusive TCN sham-versus-whitened CI; residual discrimination also remained after flattening), echoing observations of objective-dependent aperiodic weighting in EEG networks \cite{kommineni2026aperiodic,bindra2026audit}. Among tabular models, RF beat XGBoost with lower normal residual variance, consistent with variance reduction rather than a causal bagging test.

\subsection{Clinical Interpretation of Normative Scores}
When clinical labels exist, direct supervised classification achieved the same observed AUC on parameterized spectra and conventional bandpower, showing that spectral parameterization provides a more explicit spectral interpretation for normative residuals rather than universally elevating supervised accuracy. Simple age-residualized mean $\bar{\chi}$ and $\log_{10} f_k$ achieved AUCs comparable to scalar normative BAG on both unmatched and matched TUAB evaluations, indicating that much of scalar BAG's clinical signal reflects age-adjusted aperiodic structure. When healthy-only screening is the objective, multivariate one-class anomaly detection (Isolation Forest on \texttt{ap\_per}) achieved a higher AUC than scalar BAG and undecomposed anomaly baselines, aligning with one-class EEG frameworks such as EVA-Net \cite{zhang2025evanet}. Scalar BAG should therefore serve as a compact, interpretable lifespan coordinate for normative screening research rather than a stand-alone diagnostic tool, complementing rather than replacing multivariate anomaly detectors and direct spectral summaries.

\subsection{Limitations and Scope}
Several limitations frame these conclusions. First, all three cohorts are cross-sectional; BAG reflects cross-sectional neurophysiological deviation rather than longitudinal aging velocity. Second, TUAB normal labels denote unremarkable routine clinical EEG interpretations rather than verified health and lack standardized diagnosis or medication logs; sedatives and psychotropics may contribute alongside pathology. Third, cohorts differ in acquisition hardware, montages, and participant characteristics, and LEMON comprises two separated adult age bands; within-cohort replication on TDBRAIN contrasted with near-chance zero-shot clinical transfer, motivating investigation of target-site healthy calibration \cite{tveitstol2025tbme}. Fourth, although primary associations persisted after covariate adjustment and in low-artifact strata, unmeasured ocular and muscular artifacts remain potential confounders without concurrent EOG/EMG channels \cite{trondle2026artifacts}. Fifth, output correlations and retraining on whitened inputs do not uniquely identify internal neural-network representations, headline tabular comparisons are exploratory across the fixed grid with conditional inference on pooled out-of-fold predictions, and class-dependent spectral fitting failures (including implicit missingness information retained under median imputation) as well as differences in spectral shape and training variability across perturbation conditions may contribute to observed discrimination and intervention effects. Finally, evaluating leak-free EEG foundation models on independent non-TUEG clinical cohorts remains an important next step for benchmarking transferability.

\section{Conclusion}
Across three public EEG cohorts, explicit spectral parameterization highlights chronological age accuracy and clinical discrimination as distinct evaluation objectives for EEG brain-age modeling. Converged raw-waveform deep networks achieved the lowest chronological age error alongside reduced early-epoch aperiodic alignment and near-chance clinical discrimination. Separating aperiodic $1/f$ slope and spectral knee frequency preserved within-cohort discrimination across routine clinical and locally calibrated psychiatric cohorts, supported a spectral interpretation of negative EEG-BAG, and achieved higher within-cohort anomaly-detection AUC, while evaluated TUAB-to-TDBRAIN spectral models showed near-chance clinical discrimination. Chronological age error alone is therefore insufficient for evaluating the biomedical value of EEG brain-age models.

\section*{Data Availability and Acknowledgment}
TUAB v3.0.1 (\url{https://isip.piconepress.com/projects/tuh_eeg/}), TDBRAIN V3.1 (\url{https://brainclinics.com/resources/}), and LEMON preprocessed EEG (\url{http://fcon_1000.projects.nitrc.org/indi/retro/MPI_LEMON.html}, NEMAR \texttt{nm000179}) are publicly available under their respective data-use agreements. The analysis code will be made publicly available upon acceptance in a peer-reviewed journal. The authors thank IIT Mandi for computational support and the curators of TUAB, TDBRAIN, and LEMON.

\bibliographystyle{IEEEtran}
\def\IEEEbibitemsep{-1.5pt plus 0.2pt}
\bibliography{bstctl,references}

\clearpage
\setcounter{section}{0}
\setcounter{subsection}{0}
\setcounter{table}{0}
\setcounter{figure}{0}
\setcounter{equation}{0}
\renewcommand{\thesection}{S\arabic{section}}
\renewcommand{\thetable}{S\arabic{table}}
\renewcommand{\thefigure}{S\arabic{figure}}
\renewcommand{\theequation}{S\arabic{equation}}
\renewcommand{\theHsection}{S\arabic{section}}
\renewcommand{\theHtable}{S\arabic{table}}
\renewcommand{\theHfigure}{S\arabic{figure}}
\renewcommand{\theHequation}{S\arabic{equation}}
\setlength{\textfloatsep}{3.8pt plus 1.0pt minus 1.2pt}
\setlength{\dbltextfloatsep}{3.8pt plus 1.0pt minus 1.2pt}
\setlength{\dblfloatsep}{3.4pt plus 1pt minus 1pt}
\setlength{\abovecaptionskip}{1.5pt}
\setlength{\belowcaptionskip}{0.8pt}
\setlength{\abovedisplayskip}{2.5pt}
\setlength{\belowdisplayskip}{2.5pt}
\renewcommand{\topfraction}{0.95}
\renewcommand{\bottomfraction}{0.95}
\renewcommand{\textfraction}{0.05}
\renewcommand{\floatpagefraction}{0.88}
\renewcommand{\dbltopfraction}{0.95}
\renewcommand{\dblfloatpagefraction}{0.88}
\setcounter{topnumber}{6}
\setcounter{bottomnumber}{6}
\setcounter{totalnumber}{10}
\setcounter{dbltopnumber}{4}
\twocolumn[\begin{@twocolumnfalse}
\begin{center}
{\Large\bfseries Supplementary Material\par}
\vspace{4pt}
{\normalsize Spectral Parameterization Reveals a Dissociation Between Chronological Age Prediction and Clinical Discrimination in EEG Brain-Age Modeling\par}
\vspace{8pt}
\end{center}
\end{@twocolumnfalse}]

\noindent This supplementary material details cohort demographics, preprocessing, spectral parameterization, and validation protocols (Section~S1); the TUAB representation-by-estimator comparison, class-specific knee identifiability, five-fold sensitivity analysis under a common validation protocol (including \texttt{add\_indicator=False}), selected pairwise DeLong tests, and permutation analyses (Section~S2); age-bias sensitivity, multivariable and artifact-stratified models, and alternative benchmarks including direct age-residualized spectral baselines (Section~S3); exact deep architectures, optimization protocols, 72-run perturbations, epoch alignment, and controlled spectral perturbation experiments (Section~S4); and TDBRAIN eyes-open (\texttt{restEO}), zero-shot clinical transfer, and LEMON CIs (Section~S5).

\section{Demographics, Preprocessing, and Validation Protocol}
\subsection{Cohort Demographics and Pre/Post-Matching Balance}
Table~\ref{tab:s1_cohorts} reports subject counts, ages, and sex across all splits. On TUAB ($N=2,314$ unique subjects across 2,978 recordings), 2,260 subjects had a single clinical label and 54 appeared in both normal and abnormal groups across separate clinical sessions (train 1,755 unique: 1,049 normal, 752 abnormal; val 308 unique: 183, 133; official test 251 pure-label: 147, 104). Greedy 1:1 sex matching and age matching within $\pm 5$ yr without replacement yielded 83 balanced test pairs (post-matching mean age: abnormal 53.24 yr vs. normal 53.00 yr; mean $|\Delta\text{age}| = 1.16$ yr, max 5.0 yr; 2,000 pair-resampled bootstrap iterations). TDBRAIN V3.1 comprised 2,776 2-min recordings (1,390 \texttt{restEC}, 1,386 \texttt{restEO}) across 1,299 subjects (1,295 first-session EC/EO pairs). LEMON comprised 400 EC/EO files (200 healthy adults); one participant (\texttt{sub-010270}, 2 files: EC and EO) lacked age metadata, leaving 398 age-valid files across 199 subjects (199 EC, 198 EO, and 1 non-standard filename \texttt{sub-010229\_E0\_raw.fif} excluded from EO and paired analyses, yielding 198 paired EC/EO subjects).

\begin{table}[t]
\centering
\caption{Cohort Demographics by Split and Group (Age Mean (SD) in Years and Sex Counts).}
\label{tab:s1_cohorts}
\scriptsize
\renewcommand{\arraystretch}{1.01}
\setlength{\tabcolsep}{1.5pt}
\begin{tabular}{@{}llccc@{}}
\toprule
\textbf{Cohort} & \textbf{Split / Group} & \textbf{$N$} & \textbf{Age Mean (SD)} & \textbf{Sex (M/F)} \\
\midrule
TUAB & Train Norm / Abn & 1049/752 & 44.3(16.2)/54.2(17.4) & 474/575; 361/391 \\
TUAB & Val Norm / Abn & 183/133 & 43.2(16.0)/52.9(18.0) & 71/112; 75/58 \\
TUAB & Test Norm / Abn & 147/104 & 44.6(16.5)/56.7(18.2) & 64/83; 53/51 \\
TUAB & Match ($\pm 5$ yr) & 83 / 83 & 53.0 / 53.2 ($|\Delta|$=1.16) & Exact sex match \\
\midrule
TDBRAIN & HC / Clin. (\texttt{EC}) & 179 / 868 & 40.3(17.1) / 41.1(19.2) & 75/104; 477/391 \\
TDBRAIN & MDD / ADHD & 319/196 & 45.7(13.9)/23.2(14.7) & 150/169; 131/65 \\
TDBRAIN & SMC/OCD/PD & 89/47/25 & 65.2 / 32.8 / 61.3 & 37/52; 27/20; 19/6 \\
\midrule
LEMON & Young / Older & 137 / 62 & 25.5 / 67.7 (5-yr) & 128 / 71 (total) \\
\bottomrule
\end{tabular}
\end{table}

\begin{table*}[t]
\centering
\caption{TUAB Representation-by-Estimator Comparison (Harmonized 60 s, Official Test $n=251$ Pure-Label Subjects; Normal Age MAE in yr and Clinical Neg-BAG AUC).}
\label{tab:s2_factorial}
\scriptsize
\renewcommand{\arraystretch}{0.95}
\setlength{\tabcolsep}{3.3pt}
\begin{tabular}{@{}lcccccccccc@{}}
\toprule
\textbf{Representation (Input Dim.)} & \multicolumn{2}{c}{\textbf{Ridge}} & \multicolumn{2}{c}{\textbf{ElasticNet}} & \multicolumn{2}{c}{\textbf{Random Forest}} & \multicolumn{2}{c}{\textbf{XGBoost}} & \multicolumn{2}{c}{\textbf{MLP}} \\
\cmidrule(lr){2-3}\cmidrule(lr){4-5}\cmidrule(lr){6-7}\cmidrule(lr){8-9}\cmidrule(lr){10-11}
 & MAE (yr) & AUC & MAE (yr) & AUC & MAE (yr) & AUC & MAE (yr) & AUC & MAE (yr) & AUC \\
\midrule
\texttt{ap\_fixed} (42) & 12.50 & 0.555 & 12.63 & 0.556 & 13.29 & 0.636 & 13.30 & 0.576 & 13.19 & 0.457 \\
\texttt{ap\_knee} (84) & 12.88 & \textbf{0.705} & 13.05 & 0.625 & 12.50 & 0.689 & 12.43 & 0.600 & 12.85 & 0.600 \\
\texttt{per} (315) & 11.09 & 0.586 & 12.58 & 0.513 & 11.60 & 0.642 & 10.72 & 0.589 & 11.96 & 0.580 \\
\texttt{ap\_per} (357) & 10.60 & 0.652 & 11.86 & 0.549 & 11.51 & \textbf{0.727} & 10.12 & 0.651 & 11.50 & 0.647 \\
\texttt{ap\_knee\_per} (399) & 10.88 & 0.617 & 12.36 & 0.529 & 11.36 & 0.668 & 9.77 & 0.653 & 11.53 & 0.583 \\
\texttt{bandpower} (336) & 10.36 & 0.607 & 10.42 & 0.611 & 12.99 & 0.642 & 12.09 & 0.550 & 12.21 & 0.505 \\
\texttt{psd\_bins} (462) & 9.64 & 0.618 & 9.51 & 0.616 & 12.67 & 0.667 & 11.72 & 0.575 & 10.82 & 0.577 \\
\texttt{ap\_per\_plus\_bp} (693) & 9.96 & 0.593 & 11.11 & 0.537 & 11.94 & 0.684 & 10.35 & 0.630 & 11.22 & 0.588 \\
\bottomrule
\end{tabular}
\end{table*}

\subsection{Preprocessing, Channels, and Spectral Parameterization}
Across all three cohorts, zero-phase FIR bandpass filtering (1--45 Hz) was applied \emph{prior} to MNE FFT resampling (\texttt{raw.resample(100.0, npad="auto")}), attenuating 50/60 Hz line power without a separate post-resampling notch filter, followed by microvolt scaling and $[-500, 500]\,\mu\text{V}$ clipping. Each cohort retained its archive-distributed reference without additional re-referencing: TUAB \texttt{01\_tcp\_ar} EDF montage (21 ch: Fp1, Fp2, F3, F4, C3, C4, P3, P4, O1, O2, F7, F8, T3/T7, T4/T8, T5/P7, T6/P8, Fz, Cz, Pz, A1, A2), TDBRAIN archive-distributed reference (19 shared ch excluding A1, A2), and LEMON MPI-Leipzig preprocessed \texttt{.fif} derivatives (NEMAR \texttt{nm000179}, distributed after common-average referencing and ICA cleaning as condition-separated EC/EO files respecting block boundaries; 18 shared ch excluding A1, A2, T7). Missing channels ($\le 4$ in LEMON) were zero-filled in raw waveform caches and stored as \texttt{NaN} in tabular spectral tables; zero TDBRAIN (0/2,776) or LEMON (0/400) recordings had unsuccessful preprocessing.

Welch PSDs (4 s Hann windows, 2 s overlap, 0.25 Hz) were parameterized per channel and 60 s segment over 1--45 Hz using \texttt{specparam} v2.0.0rc6 (\texttt{peak\_width\_limits=(1.0, 8.0)} Hz, \texttt{max\_n\_peaks=6}, \texttt{min\_peak\_height=0.05}) and averaged per recording ($2,978 \times 21 = 62,538$ recording-level channel estimates on TUAB). Canonical bands were $\delta$ $[1, 4)$, $\theta$ $[4, 8)$, $\alpha$ $[8, 13)$, $\beta$ $[13, 30)$, and $\gamma$ $[30, 45]$ Hz; highest-amplitude peaks per band gave $(c_m, A_m, w_m)$ (bandwidth $2w_m$; empty bands \texttt{NaN}). Knee frequency $f_k = k^{1/\chi}$ was computed strictly when $k > 0, \chi > 0.1$ (else \texttt{NaN}), with training $[0.5\%, 99.5\%]$ Winsorization applied \emph{after} computing $f_k$. The 336 \texttt{bandpower} features comprised 16 descriptors per channel: total $\log_{10}$ power (1), five band $\log_{10}$ powers (5), five relative band powers (5), $\log_{10}(\theta/\beta)$ and $\log_{10}(\delta/\alpha)$ ratios (2), normalized spectral entropy (1), SEF50 (1), and SEF90 (1).

\subsection{Age-Bias Correction and Symmetric Cross-Validation}
All chronological age MAEs are pre-correction predictions. Age-bias correction was fit strictly on independent normal/HC validation recordings:
\begin{align}
\widehat{\text{age}}_{\text{val}} - \text{age}_{\text{val}} &= \hat{\beta}_0 + \hat{\beta}_1 \text{age}_{\text{val}} + \varepsilon, \\
\text{BAG} &= (\widehat{\text{age}} - \text{age}) - (\hat{\beta}_0 + \hat{\beta}_1 \text{age}).
\end{align}
In TUAB 5-fold subject CV ($N=2,260$ pure-label subjects, stratified by label and age quartile), every fold split training-fold normal subjects 85/15 (subject-level) into regressor-fitting and independent bias-calibration subsets; all evaluation subjects were excluded from model fitting and calibration. In native TDBRAIN symmetric subject-level 5-fold CV ($n=179$ HC, $n=868$ clinical), HCs were stratified by age quartile and clinical cases into five diagnosis- and age-stratified disjoint folds; each fold split its 80\% training HCs 80/20 into regressor-fitting (64\% total HCs) and independent bias-calibration (16\%) subsets, scoring both held-out HCs and that fold's disjoint clinical cases with the same single fold model (\texttt{ap\_fixed} Ridge fold-level AUC mean $0.754 \pm 0.052$).

\section{TUAB Representation-by-Estimator Comparison, Knee Reliability, DeLong, and Permutation}
Tabular hyperparameters were fixed across representations: RidgeCV ($\alpha \in 10^{[-2, 4]}$, 25 log-spaced), ElasticNet ($\alpha=0.01$, $l_1=0.1$), Random Forest (300 trees, \texttt{min\_samples\_leaf}=4, \texttt{max\_features="sqrt"}), XGBoost (300 trees, depth 4, $\text{lr}=0.05$, subsample 0.8, colsample 0.5, $\lambda=2$), and MLP (128--64 ReLU, $\alpha=10^{-2}$, batch 64, $\text{lr}=10^{-3}$, early stopping). The default pipeline used \texttt{SimpleImputer(strategy="median", add\_indicator=True)}, adding binary missingness indicators for columns with training \texttt{NaN}s; expanded dimensions were identical across the official training split and all five CV fitting folds: \texttt{ap\_fixed} 42 (+0), \texttt{bandpower} 336 (+0), \texttt{psd\_bins} 462 (+0), \texttt{ap\_knee} 105 (+21), \texttt{knee\_fk} 42 (+21), \texttt{per} 630 (+315), and \texttt{ap\_per} 672 (+315). Table~\ref{tab:s2_factorial} reports the complete comparison grid. Table~\ref{tab:s3_knee} details recording-level knee identifiability, five-fold sensitivity under a common protocol with both \texttt{add\_indicator=True} and \texttt{add\_indicator=False} (explicitly noting masked $k, f_k$ vs. strict subject inclusion class balance: 1,096 normal, 657 abnormal, 37.5\% vs. 41.4\% overall), and 60 s vs. 120 s fixed-mode analysis. Table~\ref{tab:s4_delong} lists 8 key contrasts from the exploratory $m=13$ official-test family (all 13 included in the full statistical tables) and all $m=5$ 5-fold CV contrasts. Table~\ref{tab:s5_perm} details permutation and BAG blending.

\begin{table}[t]
\centering
\caption{TUAB Recording-Level Knee Identifiability (62,538 Estimates), Common-Protocol 5-Fold Sensitivity ($N=2,260$, With and Without Missingness Indicators), and 60 s vs. 120 s Fixed-Mode Analysis.}
\label{tab:s3_knee}
\scriptsize
\renewcommand{\arraystretch}{0.95}
\setlength{\tabcolsep}{0.9pt}
\begin{tabular}{@{}lcc@{}}
\toprule
\textbf{Diagnostic / 5-Fold Setting} & \textbf{OOF AUC [95\% CI]} & \textbf{Fold Mean$\pm$SD} \\
\midrule
\multicolumn{3}{@{}l}{\emph{Recording-Level Knee Identifiability (2,978 rec $\times$ 21 ch = 62,538)}} \\
All finite / NaN (of 62,538) & \multicolumn{2}{c}{81.1\% finite (18.9\% NaN); med $f_k$=7.13 Hz} \\
In 1--45/$<1$/$>45$ Hz (fin.) & \multicolumn{2}{c}{93.3\%/6.6\%/0.1\% (75.6/5.3/0.1\% all)} \\
Normal vs. Abn. finite (med $f_k$) & \multicolumn{2}{c}{85.5\% (9.66 Hz) vs. 76.4\% (4.74 Hz)} \\
Fixed/Knee $R^2$ (Norm./Abn.) & \multicolumn{2}{c}{Fixed 0.918/0.924; Knee 0.920/0.931} \\
\midrule
\multicolumn{3}{@{}l}{\emph{Default Pipeline (\texttt{add\_indicator=True}; $N=2,260$ except Strict)}} \\
\texttt{ap\_knee} Ridge (all; 81\% ch) & 0.747 [0.726, 0.768] & 0.748$\pm$0.028 \\
Mask $k,f_k$ 1--45 (2141 w/$\ge$1\textsuperscript{\ddag}) & 0.732 [0.712, 0.754] & 0.732$\pm$0.039 \\
Mask $k,f_k$ $R^2\ge .85$ (2101 w/$\ge$1) & 0.713 [0.690, 0.734] & 0.714$\pm$0.048 \\
Strict $\ge$50\% ($n$=1753: 1096/657) & \textbf{0.755} [0.730, 0.778] & 0.757$\pm$0.046 \\
Missingness only (rev. 0.577) & 0.423 [0.398, 0.447] & 0.415$\pm$0.047 \\
\texttt{ap\_knee\_no\_off} Ridge (63) & 0.744 [0.723, 0.765] & 0.745$\pm$0.022 \\
\midrule
\multicolumn{3}{@{}l}{\emph{No Missingness Indicators (\texttt{add\_indicator=False}; Original Spectral Features)}} \\
\texttt{ap\_knee} Ridge (84; test 0.644) & 0.692 [0.669, 0.714] & 0.692$\pm$0.022 \\
\texttt{ap\_knee\_no\_off} (63; test 0.673) & 0.702 [0.679, 0.725] & 0.703$\pm$0.026 \\
\texttt{knee\_fk} only (21; test 0.712) & \textbf{0.715} [0.694, 0.737] & 0.716$\pm$0.024 \\
\texttt{knee\_fk} mask $R^2\ge .85$ (21) & \textbf{0.716} [0.695, 0.738] & 0.717$\pm$0.016 \\
Strict $\ge$50\% ($n$=1753; no ind.) & \textbf{0.755} [0.731, 0.778] & 0.755$\pm$0.033 \\
\texttt{ap\_per} RF (357; test 0.712) & 0.696 [0.674, 0.717] & 0.696$\pm$0.025 \\
\midrule
\multicolumn{3}{@{}l}{\emph{Window Sensitivity (Test AUC: 60 s vs. 120 s Fixed-Mode\textsuperscript{\dag})}} \\
\texttt{ap\_per}/\texttt{fix}/\texttt{per} RF & 60s: 0.727/0.636/0.642 & 120s: 0.705/0.622/0.581 \\
\bottomrule
\multicolumn{3}{@{}p{3.36in}}{\footnotesize \textsuperscript{\ddag}All $N=2,260$ scored; counts indicate subjects with $\ge 1$ valid knee after masking invalid $k, f_k$ (not $b,\chi$) to median. \textsuperscript{\dag}120 s used fixed-mode fits only.}
\end{tabular}
\end{table}

\begin{table}[t]
\centering
\caption{Selected Pairwise DeLong Comparisons on TUAB Official Test (8 of $m=13$ Exploratory Family) and Conditional 5-Fold OOF ($N=2,260$, Full $m=5$ Family).}
\label{tab:s4_delong}
\scriptsize
\renewcommand{\arraystretch}{0.95}
\setlength{\tabcolsep}{2.0pt}
\begin{tabular}{@{}llccc@{}}
\toprule
\textbf{Model A vs. Model B} & \textbf{Split} & \textbf{$\Delta\text{AUC}$} & \textbf{$z$} & \textbf{$p_{\text{Holm}}$} \\
\midrule
\texttt{ap\_per} RF vs. ShallowFBCSP ens. & Test & $+0.201$ & 4.88 & $9.8\times 10^{-6}$ \\
\texttt{ap\_per} RF vs. ResNet1D-TCN ens. & Test & $+0.266$ & 6.56 & $6.8\times 10^{-10}$ \\
\texttt{ap\_per} RF vs. Compact1D-CNN ens. & Test & $+0.235$ & 6.24 & $5.2\times 10^{-9}$ \\
\texttt{ap\_per} RF vs. EEGNet ens. & Test & $+0.164$ & 4.34 & $1.1\times 10^{-4}$ \\
\texttt{ap\_knee} Ridge vs. ShallowFBCSP ens. & Test & $+0.179$ & 4.01 & $4.3\times 10^{-4}$ \\
\texttt{ap\_knee} Ridge vs. ResNet1D-TCN ens. & Test & $+0.244$ & 5.51 & $4.0\times 10^{-7}$ \\
\texttt{ap\_knee} Ridge vs. Compact1D-CNN ens. & Test & $+0.213$ & 4.94 & $7.9\times 10^{-6}$ \\
\texttt{ap\_knee} Ridge vs. EEGNet ens. & Test & $+0.142$ & 3.28 & $6.2\times 10^{-3}$ \\
\midrule
\texttt{ap\_knee} Ridge vs. \texttt{ap\_per} RF & 5-fold & $+0.049$ & 4.65 & $3.3\times 10^{-6}$ \\
\texttt{ap\_knee} Ridge vs. \texttt{psd\_bins} Ridge & 5-fold & $+0.084$ & 6.88 & $1.2\times 10^{-11}$ \\
\texttt{ap\_knee} Ridge vs. \texttt{psd\_bins} RF & 5-fold & $+0.093$ & 7.72 & $3.6\times 10^{-14}$ \\
\texttt{ap\_knee} Ridge vs. \texttt{bandpower} RF & 5-fold & $+0.130$ & 10.16 & $1.1\times 10^{-23}$ \\
\texttt{ap\_knee} Ridge vs. \texttt{ap\_fixed} RF & 5-fold & $+0.125$ & 10.26 & $5.5\times 10^{-24}$ \\
\bottomrule
\end{tabular}
\end{table}

\begin{table}[t]
\centering
\caption{Feature-Group Permutation of \texttt{ap\_per} RF (Top) and Post-Hoc Standalone BAG Ensemble Analysis (Bottom).}
\label{tab:s5_perm}
\scriptsize
\renewcommand{\arraystretch}{0.95}
\setlength{\tabcolsep}{1.1pt}
\begin{tabular}{@{}lcccc@{}}
\toprule
\textbf{Group / Ensemble} & \textbf{AUC} & \textbf{Drop [95\% CI]} & \textbf{$\Delta\mu$} & \textbf{$\Delta$MAE} \\
\midrule
Intact \texttt{ap\_per} RF & 0.727 & 0.000 & $-4.34$ & 0.00 \\
Perm. Aperiodic (42) & 0.588 & 0.139 [0.088, 0.196] & $-1.75$ & $+0.96$ \\
Perm. Periodic (315) & 0.726 & 0.001 [$-0.038, 0.043$] & $-4.60$ & $+1.89$ \\
Perm. Alpha (63) & 0.732 & $-0.005$ [$-0.029, 0.021$] & $-4.70$ & $+0.83$ \\
Perm. Theta (63) & 0.707 & 0.020 [$-0.005, 0.042$] & $-3.52$ & $+0.47$ \\
Perm. Beta (63) & 0.742 & $-0.015$ [$-0.032, 0.002$] & $-4.92$ & $+0.57$ \\
\midrule
$w_{\text{ap}}=0.00$ (\texttt{per} RF) & 0.642 & --- & $-2.13$ & --- \\
$w_{\text{ap}}=0.25$ (blend) & 0.667 & --- & $-2.19$ & --- \\
$w_{\text{ap}}=0.50$ (blend) & 0.669 & --- & $-2.25$ & --- \\
$w_{\text{ap}}=0.75$ (blend) & 0.655 & --- & $-2.31$ & --- \\
$w_{\text{ap}}=1.00$ (\texttt{ap\_fix}) & 0.636 & --- & $-2.38$ & --- \\
\bottomrule
\end{tabular}
\end{table}

\section{Age-Bias Sensitivity, Artifact Controls, and Alternative Normative Benchmarks}
\begin{figure*}[t]
\centering
\includegraphics[width=0.84\textwidth]{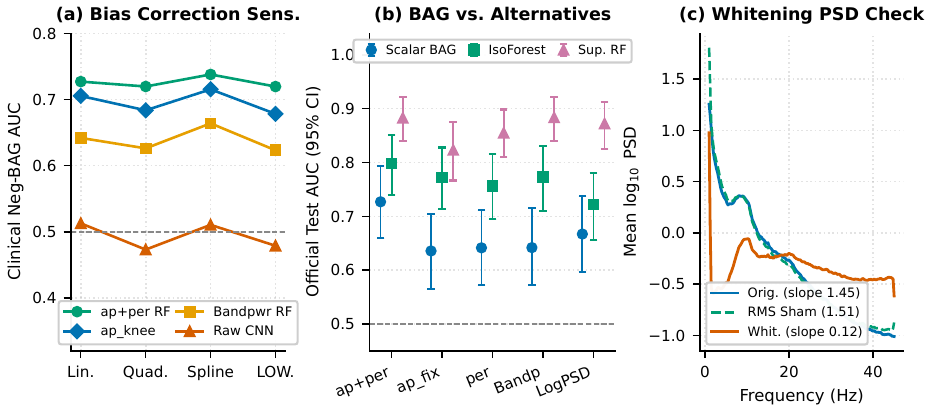}
\caption{Sensitivity, alternative benchmarks, and spectral perturbation verification on TUAB official test ($n=251$). (a) Clinical Neg-BAG AUC across linear, quadratic, cubic B-spline, and LOWESS bias corrections. (b) Point estimates and 95\% bootstrap CIs comparing scalar BAG (RF), normal-only Isolation Forest, and supervised RF. (c) Channel-averaged 1--45 Hz Welch $\log_{10}$ PSD across 120 randomly sampled test segments (seed 20260613): whitening flattens broadband slope (1.45 to 0.12; centered RMS shift 0.495 per-channel, 0.492 channel-averaged) while retaining alpha/beta prominence ($r=0.998$), whereas the magnitude-matched zero-slope sham matches centered RMS shift (0.502 per-channel, 0.502 channel-averaged) while preserving steep slope (1.51).}
\label{fig:s1_robust}
\end{figure*}

Fig.~\ref{fig:s1_robust} shows age-bias sensitivity (a), scalar BAG vs. anomaly/supervised RF with CIs (b), and Welch $\log_{10}$-PSD verification of $1/f$ whitening vs. magnitude-matched sham (c). Table~\ref{tab:s6_nonlin} confirms ordering across bias methods. Table~\ref{tab:s7_artifact} reports multivariable logistic models (all seven covariates for both \texttt{ap\_per} RF and \texttt{ap\_knee} Ridge) and artifact-stratified AUCs (clipping splits at zero vs. $>0$ due to ties at zero). Table~\ref{tab:s8_nonbag} reports alternative benchmarks, including direct age-residualized spectral baselines fit strictly on training normals ($n=1,049$): $r_i = m_i - (\hat{\alpha}_0 + \hat{\alpha}_1 \text{age}_i)$ with pre-specified physiological sign ($+r_i$ for channel-mean $\bar{\chi}$, $\hat{\alpha}_0=1.366, \hat{\alpha}_1=-0.0040$; $-r_i$ for channel-mean in-range $\log_{10} f_k$ excluding missing channels prior to averaging, $\hat{\alpha}_0=0.783, \hat{\alpha}_1=+0.0031$; missing recording residuals imputed by training-normal median).

\begin{table}[t]
\centering
\caption{Sensitivity to Age-Bias Correction (TUAB Test Neg-BAG AUC).}
\label{tab:s6_nonlin}
\scriptsize
\renewcommand{\arraystretch}{0.95}
\setlength{\tabcolsep}{1.7pt}
\begin{tabular}{@{}lcccc@{}}
\toprule
\textbf{Model} & \textbf{Linear} & \textbf{Quadratic} & \textbf{Spline} & \textbf{LOWESS} \\
\midrule
\texttt{ap\_per} RF & \textbf{0.727} & \textbf{0.720} & \textbf{0.738} & \textbf{0.720} \\
\texttt{ap\_knee} Ridge & 0.705 & 0.684 & 0.715 & 0.678 \\
\texttt{psd}/\texttt{bandp.} RF & 0.667/0.642 & 0.646/0.626 & 0.685/0.664 & 0.643/0.623 \\
\texttt{per}/\texttt{ap\_fix} RF & 0.642/0.636 & 0.640/0.603 & 0.657/0.655 & 0.642/0.599 \\
Raw 1D-CNN (1-seed\textsuperscript{\dag}) & 0.513 & 0.473 & 0.511 & 0.479 \\
\bottomrule
\multicolumn{5}{@{}l}{\footnotesize \textsuperscript{\dag}3-seed Compact1D-CNN ensemble linear AUC: 0.492 [0.412, 0.570].}
\end{tabular}
\end{table}

\begin{table}[t]
\centering
\caption{Multivariable Logistic Models and Artifact-Stratified AUCs (\texttt{ap\_per} RF and \texttt{ap\_knee} Ridge, TUAB Official Test $n=251$).}
\label{tab:s7_artifact}
\scriptsize
\renewcommand{\arraystretch}{0.95}
\setlength{\tabcolsep}{1.5pt}
\begin{tabular}{@{}llccc@{}}
\toprule
\textbf{Model} & \textbf{Predictor (z-scored)} & \textbf{OR} & \textbf{$z$} & \textbf{$p$} \\
\midrule
\multirow{7}{*}{\texttt{ap\_per} RF} & Neg-BAG (per SD) & \textbf{2.03} & 3.82 & $1.34\times 10^{-4}$ \\
 & Chronological age & 1.75 & 3.40 & $6.77\times 10^{-4}$ \\
 & Sex (male) & 1.51 & 1.34 & 0.179 \\
 & Amplitude clipping frac. & 1.18 & 1.15 & 0.252 \\
 & EMG gamma (30--45 Hz) & 0.64 & $-1.83$ & 0.068 \\
 & EOG Fp delta (1--4 Hz) & 1.06 & 0.32 & 0.752 \\
 & High/mid (40--45/20--30) & 1.74 & 2.19 & 0.029 \\
\midrule
\multirow{2}{*}{\texttt{ap\_knee}\textsuperscript{\dag}} & Neg-BAG (per SD, full) & \textbf{1.56} & 2.43 & 0.015 \\
 & Chronological age & 1.89 & 3.94 & $8.25\times 10^{-5}$ \\
\midrule
\multicolumn{5}{@{}l}{\emph{Stratified \texttt{ap\_per} RF AUC [95\% CI] (Median Split; Clipping 0 vs. $>0$)}} \\
EMG $\gamma$ & Low (126) / High (125) & \multicolumn{3}{c}{0.710 [.617,.796] / 0.680 [.570,.786]} \\
EOG $\delta$ & Low (126) / High (125) & \multicolumn{3}{c}{0.650 [.548,.754] / 0.772 [.683,.854]} \\
Clipping & Zero (217) / $>0$ (34) & \multicolumn{3}{c}{0.725 [.652,.793] / 0.736 [.556,.902]} \\
\bottomrule
\multicolumn{5}{@{}p{3.36in}}{\footnotesize \textsuperscript{\dag}Other \texttt{ap\_knee} covariates: Sex OR=1.52 ($p=.167$), Clip 1.20 ($p=.205$), EMG 0.71 ($p=.155$), EOG 1.23 ($p=.239$), Hi/Mid 1.47 ($p=.108$).}
\end{tabular}
\end{table}

\addtocounter{table}{2}
\begin{table*}[t]
\centering
\caption{Epoch-by-Epoch Output Alignment (Primary \texttt{SmoothL1} Optimizer, 3-Seed Means) and Paired Epoch-2 $1/f$-Whitening vs. Magnitude-Matched Zero-Slope Sham Control (3-Seed Ensemble Paired Bootstrap 95\% CI and Nominal DeLong $p$ on TUAB Official Test).}
\label{tab:s10_epoch}
\scriptsize
\renewcommand{\arraystretch}{0.96}
\setlength{\tabcolsep}{1.5pt}
\begin{tabular}{@{}llcccccc@{}}
\toprule
\textbf{Architecture} & \textbf{Checkpoint / Intervention} & \textbf{Normal MAE (yr)} & \textbf{Neg-BAG AUC} & \textbf{$r(\text{BAG}_{\text{ap}})$} & \textbf{$r(\text{BAG}_{\text{knee}})$} & \textbf{$r(\text{BAG}_{\text{per}})$} & \textbf{Partial $r(\bar{\chi}\mid\text{age})$} \\
\midrule
\multirow{7}{*}{Compact1D-CNN} & Epoch 1 & 12.45 & \textbf{0.728} & \textbf{+0.519} & +0.464 & +0.514 & \textbf{$-0.347$} \\
 & Epoch 2 & 11.07 & 0.673 & +0.419 & +0.428 & +0.488 & $-0.316$ \\
 & Epoch 4 & 10.52 & 0.585 & +0.350 & +0.347 & +0.424 & $-0.216$ \\
 & Epoch 8 & 9.12 & 0.446 & +0.237 & +0.214 & +0.329 & $+0.008$ \\
 & Epoch 12 & 9.46 & 0.460 & +0.170 & +0.163 & +0.276 & $+0.069$ \\
 & Epoch 16 & 9.91 & 0.497 & +0.193 & +0.228 & +0.385 & $-0.081$ \\
 & Best converged & 8.52 & 0.463 & +0.238 & +0.202 & +0.351 & $+0.037$ \\
\midrule
\multirow{7}{*}{ResNet1D-TCN} & Epoch 1 & 13.77 & 0.701 & +0.435 & +0.389 & +0.230 & $-0.278$ \\
 & Epoch 2 & 13.22 & \textbf{0.751} & \textbf{+0.596} & \textbf{+0.479} & +0.403 & \textbf{$-0.345$} \\
 & Epoch 4 & 11.37 & 0.662 & +0.564 & +0.457 & +0.409 & $-0.303$ \\
 & Epoch 8 & 11.37 & 0.528 & +0.214 & +0.203 & +0.318 & $-0.057$ \\
 & Epoch 12 & 9.63 & 0.614 & +0.409 & +0.396 & +0.441 & $-0.280$ \\
 & Epoch 16 & 9.47 & 0.593 & +0.372 & +0.353 & +0.448 & $-0.248$ \\
 & Best converged & 8.31 & 0.560 & +0.284 & +0.340 & +0.413 & $-0.150$ \\
\midrule
CNN (ep=2) & Intact/Whit./Sham & 11.9/11.8/12.1 & .694/.642/.773 & \multicolumn{4}{l}{I$-$W: $+0.052$ [.010,.095] ($p=.016$); \textbf{S$-$W: $+0.131$ [.057,.203] ($p=.0003$)}} \\
TCN (ep=2) & Intact/Whit./Sham & 14.3/14.0/13.9 & .765/.689/.756 & \multicolumn{4}{l}{\textbf{I$-$W: $+0.075$ [.023,.125] ($p=.0037$)}; S$-$W: $+0.066$ [$-.010$,.135] ($p=.073$)} \\
\bottomrule
\end{tabular}
\end{table*}
\addtocounter{table}{-3}

\begin{table}[t]
\centering
\caption{Alternative Benchmarks on TUAB Official Test ($n=251$ Subject AUC).}
\label{tab:s8_nonbag}
\scriptsize
\renewcommand{\arraystretch}{0.95}
\setlength{\tabcolsep}{1.8pt}
\begin{tabular}{@{}lccccc@{}}
\toprule
\textbf{Family / Baseline} & \textbf{RF Clf.} & \textbf{XGB Clf.} & \textbf{IsoForest} & \textbf{OCSVM} & \textbf{Mahal.} \\
\midrule
\texttt{ap\_per} (357) & 0.883 & 0.881 & \textbf{0.798} & \textbf{0.783} & 0.737 \\
\texttt{ap\_fixed} (42) & 0.823 & 0.821 & 0.773 & 0.745 & 0.696 \\
\texttt{per} (315) & 0.855 & 0.860 & 0.757 & 0.739 & 0.725 \\
\texttt{bandpower} (336) & \textbf{0.883} & 0.881 & 0.773 & 0.759 & \textbf{0.744} \\
\texttt{psd\_bins} (462) & 0.872 & 0.871 & 0.722 & 0.746 & 0.614 \\
\midrule
\multicolumn{6}{@{}l}{Age-only: 0.694 [.626,.761] (matched 0.506 [.496,.518]).} \\
\multicolumn{6}{@{}l}{Age+Sex LogReg: 0.697 [.630,.765] (matched 0.506 [.495,.517]).} \\
\multicolumn{6}{@{}l}{Direct resid. $\bar{\chi}$: 0.722 [.651,.792] (matched 0.702 [.614,.780]).} \\
\multicolumn{6}{@{}l}{Direct resid. $\log_{10} f_k$: 0.691 [.626,.755] (matched 0.687 [.605,.762]).} \\
\bottomrule
\end{tabular}
\end{table}

\begin{table}[b]
\centering
\caption{72-Run Training-Regime Perturbation Analysis (3-Seed Mean $\pm$ SD, TUAB Test). Run ($n=36$) / Regime ($n=12$) $r$: CNN $0.80/0.90$; TCN $0.55/0.74$.}
\label{tab:s9_perturb}
\scriptsize
\renewcommand{\arraystretch}{0.95}
\setlength{\tabcolsep}{1.4pt}
\begin{tabular}{@{}lcccc@{}}
\toprule
\textbf{Training Regime} & \multicolumn{2}{c}{\textbf{Compact1D-CNN}} & \multicolumn{2}{c}{\textbf{ResNet1D-TCN}} \\
\cmidrule(lr){2-3}\cmidrule(lr){4-5}
 & MAE (yr) & AUC & MAE (yr) & AUC \\
\midrule
Converged & 8.83$\pm$0.37 & 0.496$\pm$0.041 & 8.24$\pm$0.42 & 0.464$\pm$0.040 \\
Early stop: ep=2 & 11.76$\pm$0.69 & \textbf{0.711$\pm$0.025} & 13.83$\pm$1.56 & \textbf{0.736$\pm$0.025} \\
Early stop: ep=4 & 10.15$\pm$1.03 & 0.588$\pm$0.030 & 10.51$\pm$0.43 & 0.642$\pm$0.009 \\
Early stop: ep=8 & 9.53$\pm$0.75 & 0.409$\pm$0.061 & 11.15$\pm$3.25 & 0.599$\pm$0.069 \\
Subsample 6\% & 13.47$\pm$0.18 & 0.703$\pm$0.060 & 13.64$\pm$0.03 & 0.649$\pm$0.122 \\
Subsample 12\% & 11.92$\pm$0.62 & 0.662$\pm$0.111 & 13.75$\pm$0.07 & 0.571$\pm$0.134 \\
Subsample 25\% & 11.15$\pm$0.44 & 0.569$\pm$0.118 & 11.89$\pm$0.51 & 0.649$\pm$0.073 \\
Subsample 50\% & 9.46$\pm$0.46 & 0.470$\pm$0.081 & 9.98$\pm$1.23 & 0.592$\pm$0.046 \\
Weight decay 0.1 & 8.96$\pm$0.44 & 0.459$\pm$0.082 & 8.64$\pm$0.27 & 0.547$\pm$0.040 \\
Weight decay 0.5 & 8.72$\pm$0.20 & 0.422$\pm$0.032 & 9.00$\pm$0.52 & 0.594$\pm$0.039 \\
Width $0.25\times$ & 8.67$\pm$0.20 & 0.469$\pm$0.052 & 8.59$\pm$0.37 & 0.513$\pm$0.039 \\
Width $0.50\times$ & 8.68$\pm$0.20 & 0.483$\pm$0.023 & 9.20$\pm$0.70 & 0.565$\pm$0.010 \\
\bottomrule
\end{tabular}
\end{table}
\addtocounter{table}{1}

\section{Deep Architectures, Optimization Protocols, and Controlled Spectral Perturbations}
All four raw-EEG deep models received $21 \times 6000$ float32 segments standardized using training-set channel-wise global mean and SD (preserving recording amplitude variance; seeds 20260613--20260615). Architecture specifications (verified trainable parameter counts on 21 ch) were: \textbf{EEGNet} (7,313 params: $F_1=16, D=2, F_2=32$, temporal kernel 51, depthwise spatial, separable kernel 15, adaptive pool 4); \textbf{ShallowFBCSPNet} (55,289 params: 40 temporal filters kernel 25, spatial mix, squaring, avg-pool 75 stride 15, log, adaptive pool 8); \textbf{Compact1D-CNN} (198,113 params: four strided Conv1D blocks 32--64--96--128, kernels 25/15/9/7, strides 4/4/2/2, BatchNorm, GELU, dropout 0.10--0.20, global avg-pool); and \textbf{ResNet1D-TCN} (280,737 params: stem Conv1D 32 + 4 dilated residual blocks $d \in \{1,2,4,8\}$, channels 32--64--64--128, concatenated adaptive avg+max pooling).

Optimization settings matched across experiments: primary TUAB benchmark, 72-run perturbations, trajectory checkpoints, and paired epoch-2 spectral perturbation controls used \texttt{SmoothL1Loss} ($\beta=0.5$ on z-scored age targets), AdamW ($\text{lr}=10^{-3}$, weight decay $10^{-3}$ unless swept), batch size 64, no LR scheduler, and up to 60 epochs with early stopping patience 10 (or fixed 2/4/8 epochs); gradient-norm clipping at 2.0 was additionally applied during the paired spectral perturbation experiments, and native TDBRAIN DL used identical loss/optimizer with batch size 32 and up to 50 epochs (patience 10). The magnitude-matched zero-slope sham perturbed each channel via $X_{\text{sham}}(f) = X(f) \cdot 10^{0.5 s_c u(f)}$ for $f \in [1, 45]$ Hz, where $u(f)$ is a shared-phase unit-RMS sinusoid in $\log_{10} f$ orthogonalized against constant and linear $\log_{10} f$ trends ($\phi \sim \mathcal{U}(0, 2\pi)$ per segment) and $s_c$ equals the centered $\log_{10}$-power RMS shift induced by $1/f$ whitening on channel $c$ (measured centered RMS shift across 120 test segments: per-channel 0.502 vs. 0.495; channel-averaged 0.502 vs. 0.492). Epoch-2 results across Tables~\ref{tab:s9_perturb} and \ref{tab:s10_epoch} reflect separate 3-seed runs and ensemble vs. per-seed reporting (Table~\ref{tab:s10_epoch} bottom reports 3-seed ensemble paired bootstrap 95\% CIs and nominal DeLong $p$).

\section{TDBRAIN Eyes-Open, Zero-Shot Clinical Transfer, and LEMON CIs}
Table~\ref{tab:s11_tdbrain_eo} summarizes native TDBRAIN V3.1 \texttt{restEO} symmetric subject-level 5-fold validation ($n=175$ HC vs. 865 clinical cases), zero-shot TUAB-to-TDBRAIN clinical screening (\texttt{restEC}), and LEMON zero-shot young-vs-older age-group AUCs with 95\% bootstrap CIs.

\begin{table}[b]
\centering
\caption{TDBRAIN Native \texttt{restEO} Symmetric CV, Zero-Shot TUAB-to-TDBRAIN Clinical Transfer (\texttt{restEC}), and LEMON Young-vs-Older AUCs [95\% CI].}
\label{tab:s11_tdbrain_eo}
\scriptsize
\renewcommand{\arraystretch}{0.95}
\setlength{\tabcolsep}{1.2pt}
\begin{tabular}{@{}lccccc@{}}
\toprule
\textbf{Model} & \textbf{EO MAE} & \textbf{EO All} & \textbf{MDD/ADHD} & \textbf{ZS} & \textbf{LEMON [95\% CI]} \\
\midrule
\texttt{ap\_fixed} & 12.46 & 0.637 & 0.624/0.663 & 0.501 & 0.713 [0.643, 0.786] \\
\texttt{ap\_knee} & 11.97 & 0.635 & 0.625/0.681 & --- & --- \\
\texttt{per} & 12.91 & 0.564 & 0.542/0.561 & 0.535 & 0.831 [0.762, 0.885] \\
\texttt{ap\_per} & 11.54 & 0.569 & 0.526/0.621 & 0.494 & \textbf{0.907} [0.858, 0.945] \\
\texttt{bandpower} & 10.27 & 0.657 & 0.611/0.752 & 0.506 & 0.818 [0.743, 0.883] \\
\texttt{psd\_bins} & 10.71 & 0.627 & 0.578/0.736 & 0.473 & 0.791 [0.714, 0.857] \\
\bottomrule
\end{tabular}
\end{table}

\end{document}